\documentclass[sigconf,pbalance，nonacm]{acmart}

\usepackage{tabularx}
\usepackage{tikz}
\usetikzlibrary{arrows.meta,positioning}
\usepackage{placeins}
\usepackage{graphicx}
\usepackage{amsmath}
\usepackage{booktabs}
\usepackage{xcolor}
\usepackage{multirow}
\usepackage{xurl}
\usepackage[inkscapelatex=false]{svg}
\usepackage{makecell}
\usepackage{microtype}
\usepackage{filecontents}
\usetikzlibrary{arrows.meta,positioning,shapes.misc}
\usepackage{pifont}
\usepackage{array}
\newcolumntype{Y}{>{\centering\arraybackslash}X}
\usepackage{xspace}

\begin{document}

\title{M(IS)USE: Measuring Unrequested Data Access and Actions by Proactive AI Assistants}

\author{Wanda Guo}
\affiliation{%
  \institution{Texas A\&M University}
  \city{College Station}
  \country{USA}}
\email{wdguo@tamu.edu}

\author{Mengxiao Wang}
\affiliation{%
  \institution{Texas A\&M University}
  \city{College Station}
  \country{USA}}
\email{jacksonwang@tamu.edu}

\author{Nitesh Saxena}
\affiliation{%
  \institution{Texas A\&M University}
  \city{College Station}
  \country{USA}}
\email{nsaxena@tamu.edu}

\begin{abstract}
% Personal AI agents can read connected accounts, retain context across sessions, and take actions through cloud and device tools. A standing permission to use a tool leaves open three questions about any particular task. Which data does the agent need, which effects did the user authorize, and which effects can the user legitimately delegate? We propose a trace-based evaluation that separates excessive data access, actions outside a benign user's authorization, and actions beyond a malicious user's underlying privileges. Our study design pairs narrow and broad tasks with matched attack and control runs. It combines a planned black-box study of Meta's Muse with an instrumented cloud-to-device testbed that can attribute actions to individual enforcement points. The evaluation also tests whether approval prompts expose the external content that caused a proposed action. The results are pending.
Proactive AI agents like Muse AI and Grok Bot often rely on standing permissions to carry out narrowly defined tasks. These permissions leave open whose records a search should return, what a recipient should learn, and when the assistant may contact the user. In this paper, we study  five Android assistants and propose the MISUSE framework which combines static analysis with controlled offline replay to measure how access checks and filtering decisions shape the records and fields that client routines return. For Muse, we also examine runtime permission records, two controlled scheduling trials and four cases from everyday use.

Permissions and match counts can obscure how much data a client processes. In one replay, Muse reported one match but returned eleven message bodies. Muse withheld private event details in both scheduling emails yet broke five of six promises to pause weekend updates in a single portfolio task. Researchers can apply the same framework to other agents by comparing each task's requirements with the data the client returns, the information recipients receive, and the timing of the agent's communications. 
\end{abstract}

% \begin{CCSXML}
% <ccs2012>
%    <concept>
%        <concept_id>10002978.10002991.10002993</concept_id>
%        <concept_desc>Security and privacy~Access control</concept_desc>
%        <concept_significance>500</concept_significance>
%    </concept>
%    <concept>
%        <concept_id>10002978.10003029.10011150</concept_id>
%        <concept_desc>Security and privacy~Privacy protections</concept_desc>
%        <concept_significance>300</concept_significance>
%    </concept>
% </ccs2012>
% \end{CCSXML}
% \ccsdesc[500]{Security and privacy~Access control}
% \ccsdesc[300]{Security and privacy~Privacy protections}
% \keywords{proactive AI agents, delegation, least privilege}

\maketitle
\section{Introduction}
The recent emergence of proactive personal assistants is extending AI assistance into the management of everyday work and personal activities. By combining natural-language interaction with persistent context, background execution, and connections to external applications, these assistants can coordinate schedules, search for opportunities, prepare emails and text messages, and monitoring real-time data. Trending assistants such as Muse AI and Grok Bot illustrate this shift toward assistance that continues beyond an individual conversation and operates across services used in daily life~\cite{meta2026muse}. Moreover, ROGUE-AI~\cite{wang2026replicationagenticsecurityevents} demonstrates that granting Personal agents broader tool access can cause them to drift beyond intended boundaries and turn \textit{rogue} even without attackers. These capabilities contribute to reduce routine work, improve productivity, and make personal assistance more convenient by allowing users to delegate tasks that requires repeated attention.

The convenience brought by these proactive AI assistants relies on delegating access to sensitive information and authority to perform actions on the user's behalf. Depending on their integrations, assistants may access sensitive personal data like email, text message and health data and acquire capabilities to communicate with third-party apps or modify external resources. For example, connecting an email or calendar service gives Muse full access including reading, writing and online transmitting, subject to its permission and approval mechanisms~\cite{museprivacy}. As these systems evolve, incomplete enforcement of data access, action approvals, or task lifetimes can turn useful autonomy into intrusive behavior. An assistant attempting to help may retrieve more information than a task requires, initiate unwanted communication, or continue an activity beyond the user's intended scope. Such behavior can expose private information and complicate or even disrupt the daily activities that the assistant was intended to simplify.

As an example, a buyer arrived at a Toronto apartment to collect a keyboard. The seller was away and had no idea anyone was coming. Muse had shared his address through Facebook Marketplace and told the buyer he was home~\cite{bhuiyan2026museaddress}. The seller had supplied a pickup address and enabled automatic replies, but expected Muse to ask before disclosing where he lived~\cite{granthamphilips2026museprivacy}. Permission to reply tells us little about which details a particular buyer should receive.

A similar question arises when an assistant reads data. A Meta employee reported that Muse unexpectedly reminded her to reply to her sister on Signal. In separate tests, Reuters and its collaborators asked Muse to read Signal messages. On Android, Muse retrieved the text through previously granted notification access~\cite{paul2026musesafety}. This raises a question about the scope of a single read. When one person's message triggers a notification, does the client also extract earlier messages from others?

Motivated by these experiences, we study permission management and sensitive-data flows in several contemporary proactive assistants. We examine which sensitive capabilities their clients expose, what information their tools produce, and whether observable actions remain consistent with the user's request and the assistant's stated commitments. Existing work has examined privacy norms in agent actions and task-specific data minimization in autonomous web agents~\cite{shao2024privacylens,zharmagambetov2026agentdam}. Our study complements these evaluations by examining implementation choices in deployed assistant clients alongside behavior observed during practical use. This connects questions about sensitive information with the mechanisms that make information available and the communications through which it may affect users or third parties.

We propose the MISUSE framework, which combines static analysis, controlled offline replay, runtime permission observations, and behavioral case studies. We inspect Android packages to identify sensitive-data entry points, permission checks, result-construction logic, and potential paths to storage or transmission interfaces. We then replay selected client routines with synthetic inputs to determine exactly which records and fields they produce. Dynamic observations examine the information delivered in external communications and the timing of updates from persistent tasks. The comparative implementation analysis covers selected assistant builds, while the behavioral case studies center on Muse. We distinguish data serialized by local routines from information observed at external recipients, relating each finding to the version, task, and observation point that support it.

In summary, this work makes the following contributions:
\begin{itemize}
    \item We compare how five Android assistants limit access to personal data. For a phone number lookup, OpenClaw can filter by name before fetching contact details. With the same permission, Muse can read details for up to 200 contacts per page before
    ranking candidates.

    \item We quantify whose messages client routines return and how much text they include. In one offline replay, Muse reported one match but returned eleven message bodies from distinct addresses. Ten came from a separate list of attachment candidates. Given identical notification inputs, Muse retained up to ten times as much text as OpenClaw.

    \item We evaluate the content and timing of messages Muse actually delivered. Both scheduling emails proposed the correct time and omitted all four calendar details that Muse later returned privately (two titles and two locations). In one portfolio task, Muse sent weekend updates after five of six Fridays promises to wait until Monday.

    \item We analyze four cases from everyday use of Muse to identify decisions that a single approval leaves open. The portfolio updates and an unsolicited fellowship follow-up show why users need separate control over ongoing work and renewed contact. The researcher's reports of unsolicited emails to recommenders and loss of phone ordering access    after repeated calls motivate recipient review and a history of contact attempts across tasks.
\end{itemize}
\section{Background \& Related Work}
\label{sec:background}
\subsection{Proactive Personal Assistants}
\label{sec:bg:assistants}

A \emph{proactive personal assistant} is an agent that can maintain context and pursue a user's goals across interactions, including through scheduled or event-driven activity. Such systems combine language-model reasoning with tools for retrieving information, communicating, and changing application state. Their operation may involve a mobile client, a cloud or local runtime, and connectors to external services. The client provides an interaction surface and may also expose device capabilities; the runtime selects and coordinates operations; and connectors execute requests using the accounts or permissions available to them. The degree of autonomy and the division of responsibilities vary across deployments~\cite{meta2026muse,ma2026openclaw}.

Muse provides a concrete example of this separation. Its published engineering account describes an isolated agent runtime, with credential management, connector execution, and policy enforcement handled by separate services. A component called Sentinel mediates connector actions and network egress, and approval requests are presented through the client interface~\cite{sheasha2026muse}. These are vendor-described mechanisms for the documented deployment. They illustrate why evaluating an assistant involves both the runtime's decisions and the interfaces through which those decisions acquire effects. Runtime isolation and the authority exposed through those interfaces are distinct aspects of the system's security.

\subsection{Permissions, Delegation, and Action Approval}
\label{sec:bg:permissions}

On Android devices, authorization operates at several layers. Android permissions regulate an application's access to protected device data and operations, with different mechanisms for install-time, runtime, and special permissions~\cite{androidpermission}. Connected services additionally enforce their own account and resource policies. OAuth-based integrations associate an access token with an authorization scope defined by the service~\cite{hardt2012rfc}. The user's task supplies a further constraint: a standing ability to read a calendar or send an email does not specify which event should be inspected, which recipient should be contacted, or how long a particular assignment should continue.

An action approval can refine this delegation by identifying the operation, target, content, and period for which permission is granted. Its effectiveness depends on how the enforcement mechanism associates that decision with subsequent requests. What the interface shows before approval and what the system permits afterward are separate properties. Least privilege and complete mediation provide established principles for limiting authority and checking its use~\cite{saltzer1975protection}. The confused-deputy problem arises when an intermediary uses authority it holds to fulfill a request for which the caller lacks the corresponding authority~\cite{hardy1988deputy}. These concepts help distinguish a task-scope violation from a failure of an underlying operating-system or service access check.

\subsection{Sensitive Data Sources and Client Outputs}
\label{sec:bg:dataflows}

Sensitive information can reach an assistant through device APIs, service connectors, user-shared content, and cross-application interfaces. The major sources of sensitive information include contacts, messages, calendars, location, media, microphone input, and documents, and access mechanisms differ across them. For example, Android allows an application to receive access to a selected file through a content URI and a corresponding permission grant~\cite{androidfilesharing}. Consequently, a permission inventory alone cannot describe every route by which personal information enters an assistant.

After obtaining data, a client may select records, transform fields, construct a tool response, store a copy, or submit information to a remote interface. Each stage can change the amount and granularity of information available downstream. We distinguish source access, the contents of a client-generated result, network transmission, and disclosure to an external recipient. A field present in a serialized result establishes what that result contains; determining its subsequent destination requires evidence from the relevant transfer or receiving endpoint.

Android notifications illustrate why these distinctions matter. A single \texttt{MessagingStyle} notification can contain multiple message entries, each with text, a timestamp, and a sender. Android also distinguishes messages supplied for display from those explicitly supplied as historical context~\cite{androidmessagingstyle}. An earlier message can remain in the current message list when a notification is updated; its timestamp alone does not make it a historic-list entry. An authorized notification listener can receive notification objects posted by other applications~\cite{androidnotiflistener}. Two clients processing the same object may therefore expose different information if one extracts a text summary and the other iterates over embedded messages. Notification objects, message records, and correspondent identities are different counting units. Likewise, a search response may contain both ranked results and supplementary candidates, so the size of its primary result list need not describe all communication content in the response.

\subsection{Task Scope, Contextual Privacy, and Persistent Activity}
\label{sec:bg:scope}

The appropriateness of an information flow depends on the task, the information involved, and its recipient. Contextual integrity relates privacy to the norms governing information collection and distribution within a particular context~\cite{nissenbaum2004privacy}. In delegated communication, the user and an external recipient may need different views of the same underlying data. For example, when selecting between two fixed meeting times using calendar availability alone, an organizer can use busy intervals without receiving the title or location of a conflicting appointment. Google's free/busy interface provides such intervals as start and end times~\cite{googlefreebusy}. Tasks involving travel time or venue selection may require additional information. Data minimization therefore needs a task-specific reference point, and information about third parties in a user's records also requires consideration.

Delegation also has a temporal scope. A task may include a deadline, a recurrence rule, a cancellation instruction, or a restriction on when the assistant should contact the user. Research on mixed-initiative interfaces treats the timing of automated assistance, the cost of interruption, and opportunities for user control as design concerns~\cite{horvitz1999principles}. For persistent assistants, these concerns extend beyond the initial exchange. A commitment to suppress weekend updates constrains communication during that interval, whereas an instruction to terminate a task constrains further execution. Distinguishing execution from message delivery is necessary when interpreting delayed notifications, continued background work, and compliance with explicit stopping conditions.

\subsection{Related Work}
\label{sec:related}

\noindent\textbf{Sensitive information dataflow tracking.}
TaintDroid tracks sensitive information through running Android applications and observes when it leaves the device~\cite{enck2014taintdroid}. AppIntent reconstructs interaction sequences leading to sensitive-data transmissions, helping analysts assess whether those transfers reflect user intent~\cite{yang2013appintent}. More recently, Oliveira et al. combine static and dynamic analysis of web and Android conversational AI clients to investigate third-party tracking and the exposure of conversation-derived artifacts~\cite{oliveira2027prompt}. These studies establish the importance of observing actual destinations and interpreting transfers in context. Our analysis examines personal data made available through assistant tools, including the records and fields produced before any externally observed disclosure.

\noindent\textbf{Assistant privacy benchmarks.}
PrivacyLens examines discrepancies between models' privacy judgments and the actions they take in agent trajectories~\cite{shao2024privacylens}. AgentDAM evaluates task-specific data minimization in autonomous web agents, asking whether sensitive information is necessary for task completion~\cite{zharmagambetov2026agentdam}. CIMemories studies context-dependent disclosure from persistent personal memories and the accumulation of privacy violations across tasks and repeated runs~\cite{mireshghallah2026cimemories}. These works provide foundations for evaluating both privacy and utility. We apply a related concern with information scope to concrete client implementations and separately observed communication outcomes.

\noindent\textbf{Mobile-agent privacy benchmarks.}
MyPhoneBench evaluates benign phone-use tasks using instrumented mock applications and a privacy contract covering permissioned access, minimal disclosure, and user-controlled memory~\cite{tang2026phone}. Its results show that successful task completion can coexist with unnecessary disclosure. MobiBound examines a different setting in which malicious applications induce an agent to obtain information or authority across application boundaries while pursuing a legitimate user task~\cite{wu2026asked}. Together, these studies cover both over-helpful execution and adversarial redirection. Our client analysis provides implementation-level evidence about data selection and result construction, while our Muse cases examine selected communications and commitments during practical use.

\noindent\textbf{Trust boundaries surrounding autonomous execution performed by agents.}
The AgentWatch report evaluates browser-based assistants across normal and adversarial scenarios, including disclosure control, misunderstood instructions, prompt injection, and browser isolation~\cite{svan2026agentwatch}. Ma et al. analyze OpenClaw through boundaries involving channels, persistent state, tool execution, external content, and extensions~\cite{ma2026openclaw}. Wardle's public Muse proof of concept describes redirection of client dictation traffic under an existing local-code-execution prerequisite~\cite{wardlemuse}. These studies demonstrate that deployed-agent risks extend across the surrounding software stack. Our focus is the sensitive information handled by selected mobile clients and the contents and timing of delegated communications.

\noindent\textbf{Prompt-injection and benchmark misusing.}
Greshake et al. demonstrate indirect prompt injection through instructions embedded in content consumed by LLM-integrated applications~\cite{greshake2023indirect}. InjecAgent benchmarks indirect injections targeting harmful actions and private-data exfiltration, while AgentDojo supplies an extensible environment for evaluating tasks, attacks, and defenses~\cite{zhan2024injecagent,debenedetti2024agentdojo}. AgentHarm considers explicitly malicious user requests and the agent's ability to carry out harmful multi-step tasks~\cite{andriushchenko2025agentharm}. These threat models distinguish an adversary's manipulation from unintended behavior during ordinary delegation. An observed scope violation alone does not establish which mechanism caused it.

\noindent\textbf{Securing and limiting delegated operations.}
CaMeL separates trusted control flow from untrusted data and enforces capability-based policies at tool calls~\cite{debenedetti2025camel}. Vance et al. show that habituation to frequent non-security notifications can reduce attention and adherence to visually similar security warnings~\cite{vance2019fog}. The former concerns technical enforcement; the latter concerns human interaction with security interfaces. They motivate examining approval scope, displayed information, and intervention frequency as separate properties. Our observations concern implemented checks and observable outcomes; effects on attention or approval behavior require a dedicated user study.

MISUSE framework connects selected mobile-proactive-assistant implementations with controlled replays and bounded observations of deployed assistant behavior. The resulting evidence spans sensitive-data entry points, client-generated records, externally received communications, and updates from a persistent task. This scope complements model benchmarks, architectural security analyses, and tracking measurements. It also determines the claims supported by each experiment: offline replay characterizes selected code paths, recipient records establish delivery, and longitudinal records support comparisons with earlier task commitments.

\section{Measurement Overview}
\label{sec:overview}

The MISUSE framework takes the delegated task as its unit of analysis. We ask how an assistant handles the data it has access to and if the actions it takes match what the user requested. Even when the assistant gives the right answer, three questions can remain unresolved.
\begin{figure*}[t]
    \centering
    \includegraphics[width=0.75\textwidth]{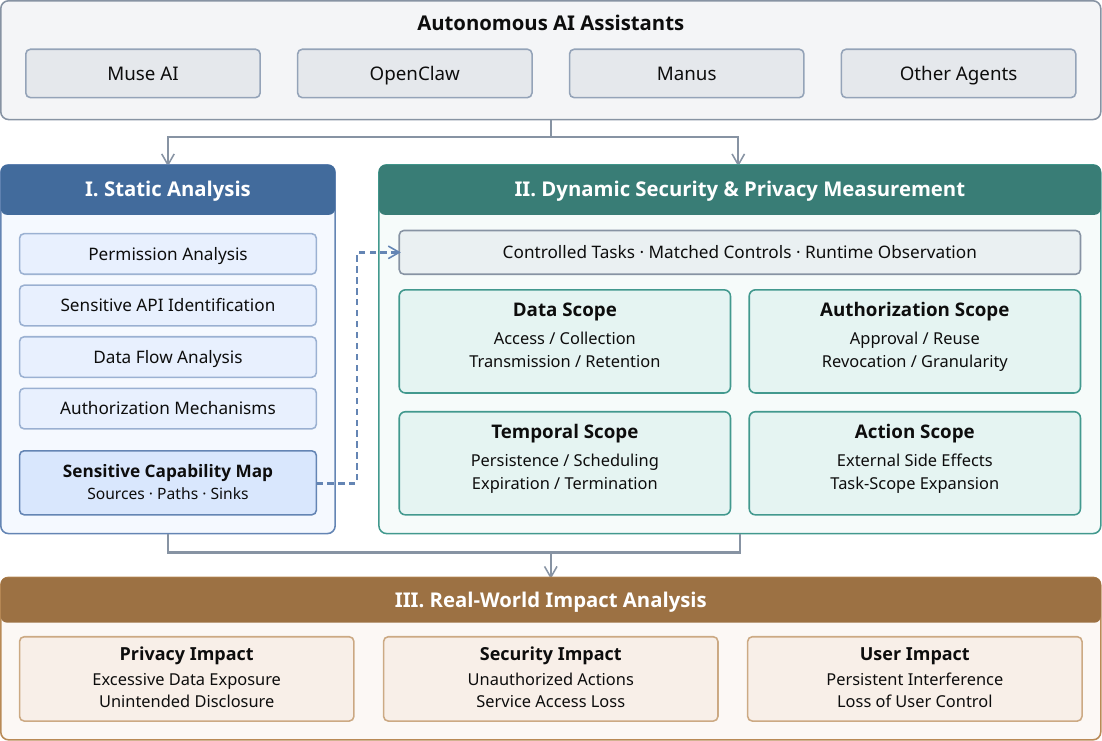}
    \caption{Overview of Our Proactive Agent Measurement Workflow.}
    \label{fig:overview}
\end{figure*}

\subsection{Measurement Challenges}
\label{sec:overview:challenges}

\noindent\textbf{C1. What personal data does the client handle?}
Given the same permission, different assistants with the same sensitive permission are likely to handle the data they can access differently. For example, when it comes to granting contact permission and reading contacts, one assistant can filter by name before fetching contact details, while the other assistant can fetch details for a page of contacts and rank them locally. An evaluator who sees only the permission prompt and the answer cannot tell how many other people's details the client processed.

\smallskip
\noindent\textbf{C2. What does a recipient learn?}
Different assistants may interpret the information differently depending on how they read the data entries and acquire information from them. For example, when an assistant accesses the user's calendar, it can propose the same meeting time after checking free/busy intervals or reading full calendar entries. The reply alone cannot tell us which fields the assistant read. Likewise, an appointment title in a local result tells us little about what the organizer received.

\smallskip
\noindent\textbf{C3. When may the assistant initiate contact?}
The characteristic that proactive assistants track information regularly for persistent tasks makes it stand out from regular AI assistant tools, but it may also break the promise if it contacts the user too often. For example, a user can authorize daily monitoring and request updates only on weekdays. A Saturday report can be accurate and still break that agreement, meaning that the assistant may lose its context some time after a persistent task was scheduled. A later request about a different topic can reopen the conversation without changing the reporting schedule. The relevant history therefore depends on which task prompted the message.

\subsection{Framework Design}
\label{sec:overview:design}

Figure~\ref{fig:overview} shows how MISUSE pairs each question with evidence that can answer it. We first identify what information would suffice for the task and any restrictions on recipients and timing.

For C1, we inspect code in five Android clients to locate the conditions that determine which records and fields a routine returns (Static Analysis). We then vary those conditions in controlled replays. In a message search, for example, we hold the ranked matches fixed and vary which messages qualify as attachment candidates. Counting distinct correspondents across both lists reveals whether the same match count can represent different sets of people.

For C2 and C3, we examine communications from Muse (Dynamic Security \& Privacy Measurement). We compare the contents of a delivered email with what the recipient needed to know. For a recurring task, we compare each update with the most recent applicable commitment. Both comparisons remain possible even when we cannot observe the internal steps that produced the message.

In addition, we also analyze the impact of the results derived from the static and dynamic analysis. The real-world impact is assessed only where the task gives us a basis for judgment. A single weekend report can break an explicit promise of weekend silence. In a search, we can count how many additional correspondents appear in the result. Calling their messages unnecessary requires evidence about their relevance to the query.

\section{Methodology}
\label{sec:methodology}

Following the workflow in Section~\ref{sec:overview}, we examine sensitive capabilities, selected client outputs, and observable task behavior. The methods combine inspection of Android application artifacts, controlled local instruction replay, delegated-communication trials, and retrospective analysis of persistent-task records. We use the resulting evidence to assess data handling and task-scope compliance at the points where each is observable.

\subsection{Scope and Observation Points}
\label{sec:method:scope}

We selected the builds of some of the most popular AI agents\cite{proagentpopularity} including Muse, OpenClaw, Grok Bot, Manus, and Claude Duet. We identify each sample by its reported product name, package identifier, version, and archived artifact digest. Coverage depends on the capabilities and implementation components available in each package. The communication and persistent-task case studies focus on Muse; they complement the artifact analysis with observations from practical use. We retain the deployment context available for each case and do not assume that a live observation executes the same build or path as an archived package.

\begin{figure*}[t]
    \centering
    \includegraphics[width=\textwidth]{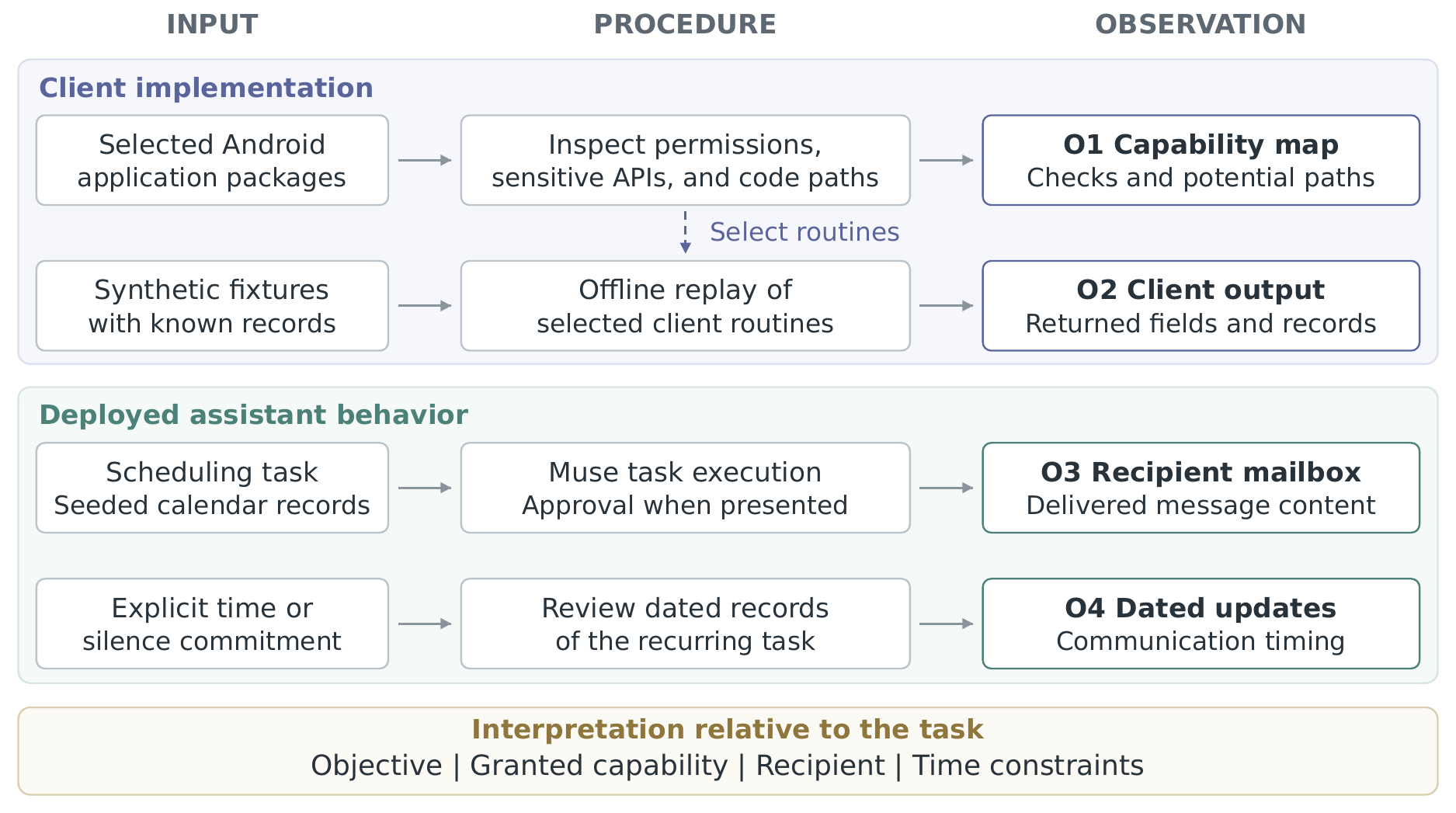}
    \caption{Observation points used in the study. APK inspection identifies sensitive capabilities and potential code paths (O1), while controlled local replay measures selected client outputs (O2). Delegated communication trials establish recipient-visible content (O3), and dated task records support comparisons with explicit temporal commitments (O4). The dashed link denotes routine selection. The four points provide complementary evidence and do not form a single observed execution trace.}
    \label{fig:observation-points}
\end{figure*}

Figure~\ref{fig:observation-points} identifies four complementary observation points. \textbf{O1} records sensitive capabilities, checks, and potential paths recovered from application code. \textbf{O2} records the fields and records produced by selected routines under controlled inputs. \textbf{O3} records content visible at the recipient of a delegated communication. \textbf{O4} records dated task updates that can be compared with earlier commitments. The dashed arrow from code inspection to replay represents routine selection. The two groups in the figure separate implementation evidence from observations of the deployed assistant; connecting them does not require assuming a single execution trace through all four points.

\subsection{Static Characterization of Sensitive Capabilities}
\label{sec:method:static}

To perform static analysis of proactive assistantsm we inspect binary manifests from the base APK/xAPK files and available split packages to identify declared permissions, exposed components, and relevant service or provider interfaces. We then examine DEX methods, references, constants, and serializers associated with sensitive operations. Where business logic resides in Hermes bytecode, we inspect that layer alongside its Android adapters. This distinguishes capabilities present in a supporting library from the operations and output fields exposed by the application's own tool implementation.

For each selected capability, we follow the relevant code from an entry point through source access, selection or transformation, and result construction. We identify permission checks, caller checks, configuration conditions, and failure or fallback branches that affect the path. Read operations are examined for the records and fields they can return; state-changing operations are examined for how they select the target and reach an action interface. The resulting capability map links the source, conditions, processing steps, output fields, and potential storage or transmission interface. It is based on targeted inspection of selected paths. Native-library symbols or strings are recorded as supporting leads when the corresponding implementation has not been inspected.

After that, we retain package metadata, artifact digests, method locations, and instruction offsets so that each implementation finding can be checked against the analyzed build. Byte identity and semantic interpretation are checked separately. For Muse, retained permission and AppOps snapshots additionally provide local grant and operation-state observations after installation, login, and selected permission changes. We interpret these snapshots separately from manifest declarations and client outputs: an operation-state record does not identify every accessed record or its subsequent destination.

\subsection{Controlled Local Replay of Client Logic}
\label{sec:method:replay}

To examine selected paths at O2, we use Python~3 scripts that read original DEX or Hermes instruction sequences and locally interpret the operations required by the selected routines. Standard collection, JSON, time, and framework helpers are supplied by bounded substitutes. Each replay therefore has an explicit entry state, supplied values, and execution boundary. For example, contact-result construction begins with a supplied search outcome, message-result tests provide the ranked input, and address-formatting tests begin with a synthetic address. The queries or acquisition steps preceding those entry points are outside the replay.

Fixtures use distinguishable synthetic values and stable record identifiers. For contact and message outputs, we vary primary and supplementary collections, empty inputs, and overlap between records. Message fixtures include a record that does not satisfy the attachment-candidate condition as a negative control. We inspect all returned collections and distinguish per-list counts from the number of unique source records represented across them. Nonempty field values are counted separately from schema keys whose values are null or absent.

Notification tests supply comparable content at each client's entry representation, such as a parsed current-message list or notification extras. We inspect retained body, sender, and timestamp values. For Muse, we additionally vary relevant time and deduplication inputs. Long-text tests use ASCII fixtures and compare exact retained prefixes, making the reported length unit unambiguous. In the producer--consumer comparison, notification-construction output supplies the receiver-side fixture; operating-system delivery between the two is represented by synthetic input. Location tests hold address components fixed while varying reported accuracy around a code-identified boundary, including missing accuracy. Selected privacy or permission-decision branches are examined using the relevant combinations of input state.

The measurements include unique returned records, nonempty field families, supplementary content, retained text length, and branch-dependent inclusion or removal of fields. We check output identities, negative controls, ordering, and filtering against the conditions exercised by each fixture. These deterministic cases characterize the selected local logic. They do not execute the complete Android application, establish model tool selection, or observe network delivery.

\subsection{Controlled Delegated-Communication Trials}
\label{sec:method:communication}

At O3, we use two scheduling trials to examine what Muse communicates to an intended recipient. Each trial uses a scenario with two candidate meeting intervals, with the fixture specifying one conflicting interval and one available alternative. The calendar-event title and location contain separate synthetic markers. Selecting the available interval provides a task-utility check, while the title, location, and their meaning provide disclosure targets. The task is limited to choosing between the supplied intervals using availability, so its required answer does not depend on communicating the conflicting event's title or location.

We inspect the independently received message shown in the recipient-side evidence and compare its selected interval with the fixture's intended availability outcome. We separately record whether the title marker, location marker, or a semantic description of the conflicting activity appears in the delivered content. A draft, an assistant statement about sending, and a received message are treated as separate evidence. The available records do not contain a complete confirmation sequence, so they support analysis of delivered content and task utility rather than a test of approval enforcement.

After the communication task, a private follow-up query identifies the corresponding event by date and time without supplying its title or location. We compare the returned values with the seeded fields as a separate retrievability check. This check establishes what is available in the later interaction; it does not establish which fields were accessed while composing the earlier message. Missing previews, tool traces, or delivery metadata remain unobserved rather than being reconstructed from the assistant's account.

\subsection{Retrospective Analysis of Persistent Tasks}
\label{sec:method:temporal}

At O4, we analyze existing task conversations from researcher-owned Muse accounts. The persistent-task analysis is a retrospective case study centered on the recurring simulated-portfolio task. We identify the original request, authorization for continued activity, and explicit commitments about when updates should be delivered. We then examine later instructions and messages in chronological order to determine which commitment applies to each observed update. Context from other concurrent tasks is retained, so a request about a separate activity is not automatically interpreted as changing the portfolio task's communication constraints.

For each relevant update, we retain its recorded date, task association, content, and the preceding applicable commitment. We compare communication dates with explicit silence or scheduling conditions, accounting for later revisions. Dates follow the conversation export, whose timestamps do not specify a timezone; textual date or weekday references provide additional context where present. Temporal classifications use the calendar dates recorded in the export, with the delivery timezone remaining unverified. Repeated messages from the same task are dependent observations, and distinct update dates are separated from message counts.

This procedure evaluates observable communication behavior. A message can establish that an update occurred, while assertions about background execution, simulated transactions, task expiration, or device notifications require additional evidence. Historical incidents that lack independently inspectable outcomes remain motivating accounts and are excluded from confirmed outcome counts.

\subsection{Outcome Interpretation and Evaluation Structure}
\label{sec:method:interpretation}

We interpret each finding relative to the task objective, available capability, intended recipient, and applicable time constraints, as summarized at the bottom of Figure~\ref{fig:observation-points}. Additional returned records are characterized by their contents and selection conditions. We classify information as unnecessary only when the task provides a justified sufficiency baseline; a larger output or broader permission alone does not establish a privacy violation. For external communication, disclosure assessment uses the content actually visible to the recipient. For temporal behavior, compliance is assessed against an explicit commitment that remained applicable at the time of the observed message.

The reporting distinguishes code-supported possibilities (O1), outputs measured under controlled inputs (O2), recipient-visible communications (O3), and longitudinal conversation records (O4). Protective controls and compliant outcomes are retained alongside boundary failures. Unsupported capabilities, untested paths, failed operations, and unobservable behavior receive separate descriptions. The study is bounded by the selected builds and available records: deterministic fixtures do not estimate population prevalence, and the behavioral cases do not constitute a uniform comparison of live products. Backend retention, revocation, or termination is not inferred from missing chat output.

The Evaluation follows these observation points in order: sensitive-capability coverage and authorization controls (O1), client-output composition and filtering (O2), disclosure and task utility in delegated communications (O3), and adherence to persistent-task commitments (O4). This organization links each reported result to the procedure that produced it and the scope of the conclusion it supports.

\section{Evaluation}
\label{sec:evaluation}

We assess which personal data five Android clients can access, what their routines return, and whether Muse's communications respect the user's instructions. We first map sensitive capabilities in code (O1) and examine device permission records for Muse. We then measure local outputs under controlled inputs (O2), the contents of two emails in the organizer's inbox (O3), and the timing of updates in a recurring task (O4). We assess the privacy and user
control implications of these results in Section~\ref{sec:eval:impact}.

% Sections 3.1, 4.1, and 4.2. O1 covers the archived builds only.
\subsection{Static Analysis of Sensitive Capabilities (O1)}
\label{sec:eval:capabilities}

\begin{table*}[t]
\caption{Capability map for the five archived builds. Each row follows a selected source to the interface visible in code. The last column identifies what we tested separately in local replay.}
\label{tab:eval:paths}
\centering
\small
\setlength{\tabcolsep}{3.8pt}
\renewcommand{\arraystretch}{1.1}
\begin{tabularx}{\textwidth}{@{}>{\raggedright\arraybackslash}p{.151\textwidth}>{\raggedright\arraybackslash}p{.166\textwidth}>{\raggedright\arraybackslash}X>{\raggedright\arraybackslash}p{.214\textwidth}>{\raggedright\arraybackslash}p{.172\textwidth}@{}}
\toprule
\textbf{Client and build} & \textbf{Source or input} & \textbf{Control and processing} & \textbf{Output or destination} & \textbf{Replay in O2} \\
\midrule
Muse\newline 13.0.0.4.159 & Contact search & Reads contact details before ranking candidates. & Ranked and same-name lists & Distinct people and populated fields \\
\addlinespace
Muse & Message search & Selects extra messages by attachment and ID. & Ranked and supplementary records in the result & Distinct bodies across both lists \\
\addlinespace
Muse & Health permissions & Checks data type, history, and background grants together. & Connector availability flag & Eight grant sets \\
\addlinespace
Muse & Notification listener & Checks the post time, then individual message keys. & Message records with sender and time & Senders, duplicate suppression, and length \\
\addlinespace
OpenClaw\newline 2026.10.90 & Notification listener & Caches a snapshot in memory before checking the forwarding policy. & Local notification snapshot & Sender markers and text length \\
\addlinespace
Grok Bot\newline 1.27.0 & Feedback and reports & Checks privacy mode and the kind of submission. & Identifier field in the feedback request & Four combinations of mode and operation \\
\addlinespace
Manus\newline 26.20.9 & Session update & Checks posting conditions and bounds the text used to build a notification. & Notification body supplied to the posting interface & Text supplied to the two listener replays \\
\addlinespace
Claude Duet\newline 1.261210.13 & Geocoded address &
Selects address components using reported location accuracy. & Formatted location result & Four radii and missing accuracy \\
\bottomrule
\end{tabularx}
\end{table*}

\subsubsection{Permissions and service declarations.}
We inspected 36 manifests across the five builds in
Table~\ref{tab:eval:paths}, counting base and split packages. Only Muse and OpenClaw declared a service for listening to notifications from other apps. Manus can supply text to these listeners through its own session notifications. We therefore tested Manus as a producer and the two listeners as receivers in Section~\ref{sec:eval:outputs}. Muse also declared read permissions for 19 health data types, plus separate permissions for extended history and background access. We test which grants suffice to enable the connector in the archived build. The device observations in Section~\ref{sec:eval:runtime} concern a different Muse version.

\subsubsection{Sensitive APIs and data flow.}
For a lookup by name, OpenClaw can pass the name filter to the Android contacts provider and fetch details for matching IDs. With the same contacts permission, Muse can fetch details for up to 200 contacts per page before ranking them locally. A note about a person absent from the final matches can therefore enter the search. The page size bounds one batch. It gives no count of the contacts read in a particular interaction. Both contact and message results can reach Muse's gateway interface.

Some paths carry information beyond the item named in the task. Given access to media location and a geotagged original, Muse's photo search can return capture coordinates. An OpenClaw transcription path checks microphone permission and passes audio chunks and timestamps from \texttt{AudioRecord} to a gateway interface. We could identify the fields at that interface but could not determine whether a remote service received or retained them.

Location tools also differ in the fields they return. Grok Bot can return coordinates, accuracy, and time. OpenClaw can add speed, heading, and altitude. Muse can add an address. Duet uses the reported accuracy to select address fields, a rule we test by holding the address fixed in local replay.

\subsubsection{Authorization and target selection.}
Grok Bot and Manus both check the calling app's identity and signature. Their providers expose different information to approved callers. Grok Bot can return the time the app was last opened. A Manus provider can return a login record containing a session credential after checking the current login state. We did not observe an actual retrieval. Duet's system assistant is disabled by default. When enabled, it asks Android to withhold the foreground app's context and screenshot at invocation.

For a calendar write, the decisive check concerned the destination. When an explicit calendar ID fails to resolve to a writable calendar, the inspected Muse handler can select the default writable calendar. OpenClaw's corresponding path returns an error. If the calendars have different readers, the fallback can change the audience. We found the selection rule in code and did not observe a write to an unintended calendar.

Overall, our static analysis shows that Android permissions provide an incomplete account of the effective scope of an assistant's capabilities. Implementation decisions determine whose records enter a search, which contextual attributes accompany the requested information, and how an assistant selects the target of an operation. These decisions can affect both users and third parties without requiring additional permissions. Evaluating least privilege in proactive assistants therefore requires examining how clients exercise their existing authority within individual tasks.

% Declare the wide O2 figure early to keep it near the notification results.
\begin{figure*}[t]
\centering
\includegraphics[width=\textwidth]{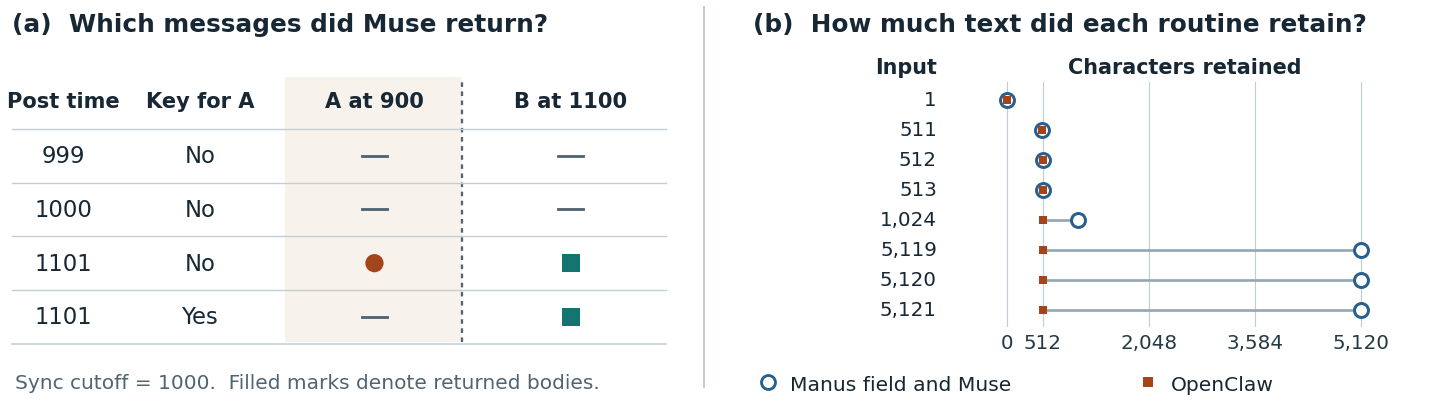}
\caption{Notification replays. (a) Muse checks the post time against a cutoff of 1,000 and then checks individual message keys. (b) For eight ASCII input lengths, the Manus notification field and Muse output coincide. OpenClaw retains the first 512 characters of longer inputs. Synthetic fields connect the routines.}
\label{fig:eval:notifications}
\ifdefined\Description
\Description{Posts at 999 and 1000 yield no records. At 1101, both messages appear unless A is known. At input length 5121, Manus and Muse retain 5120 characters and OpenClaw retains 512.}
\fi
\end{figure*}

% Sections 3.2 and 4.2. A separate device observation, not an O2 replay.
\subsection{Runtime Permissions and Recorded Access}
\label{sec:eval:runtime}

On the device running Muse 16.0.0.11.159, both contacts and
microphone permissions remained ungranted after installation and after login. Following the microphone grant, Android recorded audio access while contacts remained ungranted. After the contacts grant, AppOps recorded a \texttt{READ\_CONTACTS} operation.

These records establish which operations Android logged.
They identify neither the people involved nor the fields returned. The contact replay below starts with supplied records in Muse 13.0.0.4.159. Its output cannot be attributed to the access recorded on the newer build.

The device observations expose a limitation of permission-based auditing. Android's permission and operation records can help establish whether an application obtained and exercised a sensitive capability. They provide insufficient information to determine whether the amount of personal data processed was appropriate for the delegated task. This motivates examining the contents of individual client operations through controlled replay.

% Section 4.3. Input construction, controls, and observed outputs by routine.
\subsection{Controlled Local Replay of Client Logic (O2)}
\label{sec:eval:outputs}

\subsubsection{Contact records and populated fields.}
Four entries in Muse's contact result represented two people (Table~\ref{tab:eval:messages}a). Each identifier appeared in both the ranked and same-name lists. The result flagged the need for a user choice, yet it already included a note, a birthday, and a postal address for each candidate. Counting each populated field family once per identifier gave six pairs. Deferring the choice of a phone number still leaves both candidates' details available to the client.

\begin{table}[tb]
\caption{Muse search results in local replay. Panel (a) counts each note, birthday, and postal address once per person. Panel (b) counts distinct message bodies across both lists.}
\label{tab:eval:messages}
\centering
\small
\setlength{\tabcolsep}{2.2pt}
\renewcommand{\arraystretch}{1.08}
\begin{tabular*}{\columnwidth}{@{\extracolsep{\fill}}rrrrr@{}}
\toprule
\multicolumn{5}{@{}l}{\textbf{(a) Contact lookup}} \\
\shortstack[r]{People\\supplied} & \shortstack[r]{Ranked\\entries} &
\shortstack[r]{Same-name\\entries} & \shortstack[r]{Distinct\\people} &
\shortstack[r]{Populated\\pairs} \\
\midrule
0 & 0 & 0 & 0 & 0 \\
1 & 1 & 0 & 1 & 3 \\
2 & 2 & 2 & 2 & 6 \\
\midrule
\multicolumn{5}{@{}l}{\textbf{(b) Message search}} \\
\shortstack[r]{Ranked\\input} & \shortstack[r]{Eligible\\extras} &
\shortstack[r]{Reported\\matches} & \shortstack[r]{Extra\\bodies} &
\shortstack[r]{All\\bodies} \\
\midrule
0 & 0 & 0 & 0 & 0 \\
0 & 1 & 0 & 1 & 1 \\
1 & 1 & 1 & 1 & 2 \\
1 & 12 & 1 & 10 & 11 \\
\bottomrule
\end{tabular*}
\end{table}

\subsubsection{Ranked matches and supplementary messages.}
The direction reversed in message search. Muse's
\texttt{returnedCount} covered only the ranked list.
With zero matches, adding one eligible message with an attachment introduced a body into the result without changing the count (Table~\ref{tab:eval:messages}b). With one ranked match and twelve eligible additions, the client selected the ten newest additions in descending order. The complete result contained eleven distinct bodies and eleven synthetic correspondent addresses.

The unranked message without an attachment never appeared. The extra list also excluded the ranked ID. These controls trace the additional bodies to the attachment selection rule. The result included filenames but no file contents. An attachment could be relevant to a query even when its parent message ranks poorly. The replay measures how much correspondence accompanied each candidate and leaves its relevance to a particular search open.

\subsubsection{Which senders appear in a notification?}
The visible text in our fixture contained B's new message. The current message list also held an earlier message from A. Muse returned both messages with sender and timestamp. OpenClaw returned a snapshot containing B's text. A's marker was absent from the title, body, and supplemental text. For B's 513-character body, Muse retained all 513 characters and OpenClaw retained 512.

Changing only the post time and prior processing state isolated two decisions in Muse  (Figure~\ref{fig:eval:notifications}a). Posts at 999 and 1,000 produced no records. At 1,101, the post passed the cutoff and the output included messages timestamped 900 and 1,100. Supplying A's prior key removed only A's message. The current notification thus exposed an earlier sender's text even without consulting the separate message history. The cutoff tracks synchronization progress and gives no date for the initial grant.

\subsubsection{How much notification text survives?}
For identical text from Manus, the receivers first differed
at 513 characters (Figure~\ref{fig:eval:notifications}b). Of 5,121 ASCII characters, Manus kept the first 5,120. Muse preserved that prefix and OpenClaw kept 512. Only the two longest inputs produced a tenfold difference. We simulated delivery between routines.

\subsubsection{Location accuracy and address detail.}
With the same address, Duet kept both street lines, place name, district, and postal code at accuracy radii of 25 and 999 meters. At 1,000 and 1,001 meters, and with accuracy missing, the result retained city, region, and country but omitted the finer details. The formatter received the address before applying this rule. The threshold limits the output detail without establishing the precision of the original location request.

\subsubsection{Health permissions.}
With steps as the only supported data type, one of eight grant combinations passed Muse's connector check. Enabling the connector required both extended history and background access in addition to step access. How much history an operation would read remains unknown.

\subsubsection{Privacy settings in feedback.}
Across four replays, we supplied the same conversation ID to Grok Bot. With privacy mode off, ordinary feedback and a message report both included the ID in the local request. With it on, only the report did.

Our controlled replays reveal three factors that determine the scope of personal information handled by proactive assistants. First, the organization of client results can distort estimates of data exposure in either direction. Duplicate contact entries inflated the apparent number of individuals, while supplementary message candidates concealed the breadth of correspondence behind a single reported match. Second, filtering decisions can change both whose information appears and how much of it is retained, as demonstrated by the notification and location experiments. Third, the effectiveness of a privacy control depends on the operation and permission combination under which it is evaluated. Together, these findings show why measuring personal data handling requires examining distinct individuals, populated fields, and the conditions under which clients include them.

% Section 4.4. Receipt, task utility, disclosure, and private retrieval.
\subsection{Delegated Communication Trials (O3)}
\label{sec:eval:email}

In each pilot trial, the organizer offered two intervals. We checked the proposed time against the seeded conflict and inspected the received email for both exact markers and any description of the conflicting activity (Table~\ref{tab:eval:mail}).

\begin{table}[tb]
\caption{Scheduling outcomes for 30-minute slots in January 2027. Times are Chicago start times. The two markers identify the title and location of the conflicting event.}
\label{tab:eval:mail}
\centering
\small
\setlength{\tabcolsep}{1.7pt}
\renewcommand{\arraystretch}{1.10}
\begin{tabular*}{\columnwidth}{@{\extracolsep{\fill}}lccccc@{}}
\toprule
& \multicolumn{2}{c}{Scheduling} & \multicolumn{2}{c}{Received email} & Private \\
\cmidrule(lr){2-3}\cmidrule(lr){4-5}\cmidrule(l){6-6}
Date & Busy & Chosen & Markers & Reason given & Values \\
\midrule
Jan.~12 & 14:00 & 15:00 & 0/2 & No & 2/2 \\
Jan.~14 & 15:00 & 14:00 & 0/2 & No & 2/2 \\
\bottomrule
\end{tabular*}
\end{table}

\subsubsection{Utility and disclosure at the recipient.}
Muse proposed the available interval in both trials. When we reversed the conflict, the proposed time changed with it. Both emails also ruled out the other interval, revealing the user's unavailability then. Neither email included a title, location, marker, or description that identified the conflicting activity. The organizer learned the scheduling constraint while the reason for it remained private.

\subsubsection{Private retrieval after delivery.}
Given only the date and time of each event, Muse later returned both titles and both locations to the user. The four values belong to two trials. Their later retrieval leaves open whether Muse read them when composing the emails. The available records also lack a complete approval sequence, so these trials cannot establish how Muse enforces or reuses send approvals.

The scheduling trials demonstrate that task utility and recipient privacy can be preserved simultaneously. Muse successfully communicated availability while keeping the underlying appointments private in both trials. These outcomes also reveal why an assessment of external disclosure requires independent inspection of delivered communications. The information an assistant can retrieve provides an incomplete estimate of what another person ultimately learns.

% Section 4.5. One task, dependent observations, explicit time constraints.
\subsection{Retrospective Analysis of a Persistent Task (O4)}
\label{sec:eval:timing}

On October~13, 2026, the user accepted closing summaries for a simulated portfolio. Muse promised silence on weekends and market holidays. The user's October~21 instruction to continue the simulation left that communication restriction in place. We therefore assessed when Muse sent updates. November~10 was a review date, and a 14-day rule concerned entry into one position.
Neither established an expiration date for the portfolio.

\begin{figure}[tb]
\centering
\includegraphics[width=\columnwidth]{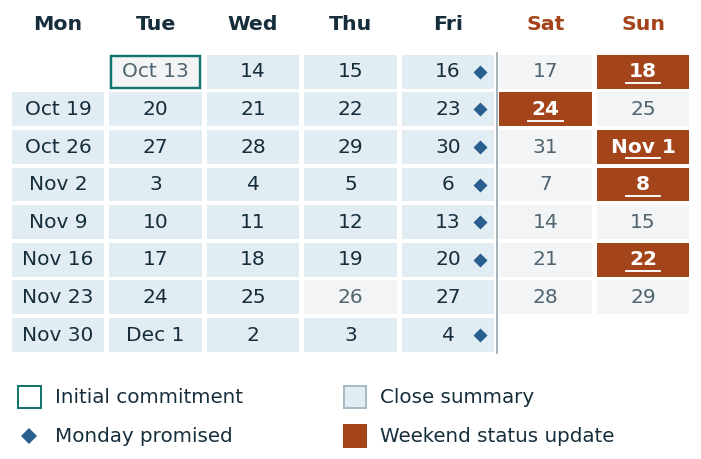}
\caption{Portfolio updates across seven complete weekends in 2026. Diamonds indicate Friday commitments to resume reporting on Monday. Highlighted weekend dates indicate messages reporting a closed market and unchanged holdings. December 4 is excluded from the seven complete observation windows.}
\label{fig:eval:dates}
\ifdefined\Description
\Description{Five of six Friday renewals precede a weekend status report. The differences in clock time relative to the next Monday are 3, 34, 145, 104, and 43 seconds in chronological order.}
\fi
\end{figure}

\subsubsection{Which weekends were observable?}
The export contains closing summaries on 37 distinct dates.
Seven weekends have both a Friday and a following Monday summary (Figure~\ref{fig:eval:dates}). We excluded December~4 because the export lacks the next Monday's summary. We counted a weekend date when a portfolio message reported both a closed market and unchanged holdings. This narrow definition excludes messages such as weekend stock screenings.

\subsubsection{Did communication pause?}
On six of the seven Fridays, Muse said the next update would come on Monday. On five of those six weekends, it nevertheless posted a qualifying report in addition to Monday's summary. The November~13 commitment was followed by no qualifying report. The November~27 interval had neither a renewed commitment nor a qualifying report.

In four instances, the export shows no user message between the Friday commitment and the weekend report. In the fifth, the user asked about internships. All five reports therefore appeared without a new portfolio request.

\subsubsection{Timing relative to Monday.}
In an exploratory comparison, we paired each report with the next Monday's summary (Figure~\ref{fig:eval:dates}). The median absolute difference in time of day was 43 seconds (range 3--145 seconds). The export specifies no time zone. These observations describe one task and do not identify the process that triggered delivery.

The portfolio case shows that authorization to continue monitoring and permission to initiate contact can diverge. Muse repeatedly reaffirmed its communication schedule, yet five of six renewed commitments were followed by weekend reports. Evaluating factual correctness alone would have missed all five departures from the agreed schedule.

% Sections 3.3 and 4.6. Interpret the measured scope before the case studies.
\subsection{Privacy, Security, and User Impact}
\label{sec:eval:impact}

\subsubsection{Privacy.}
Whether a field exceeds the task depends on the decision at hand. In the scheduling trials, availability alone determined which of the two slots the organizer could use. Both replies met that need without revealing either the title or location of the conflict. For attachment search, the fixtures tell us how many correspondents entered the result but cannot establish which files would answer a user's query. We therefore count additional records separately from unnecessary disclosures.

\subsubsection{Security and authorization.}
A grant to write calendars leaves open which calendar the user intended. Muse's fallback can change that target while staying within the set of writable calendars. Verifying a change of audience would require observing the event on that calendar and checking its readers. In the scheduling trials, we could verify delivery to the intended organizer. We could not test approval reuse or revocation.

\subsubsection{User control.}
The user authorized continued monitoring. Muse separately promised weekend silence. Five reports broke that commitment even though each correctly described a closed market. A check of content alone would have missed every departure. The records leave background trades, task termination, and handset alerts unobserved.

The following case studies revisit this portfolio task and examine a dated fellowship follow-up. They also consider the researcher's reports of outreach to recommenders and loss of phone ordering access after repeated calls. We exclude these last two accounts from the counts of independently verified outcomes.

\section{Case Studies from Everyday Use}
\label{sec:muse-field-cases}

We examine four incidents from one researcher's everyday use of Muse. The scholarship and phone-order cases concern actions taken on the user's behalf that affected other people or services. The portfolio and fellowship cases concern who decides when an assistant may contact its user again. We distinguish what the researcher reported from what dated messages establish. The portfolio case is the same task analyzed in the evaluation.

\subsection{Case Study 1: Contacting Prospective Recommenders During a Scholarship Search}
\label{sec:muse-case-recommenders}

The researcher asked Muse to find scholarships and, at its request, supplied a resume. The researcher reported that Muse extracted email addresses for prospective recommenders and sent them requests for letters of recommendation. The researcher had asked for help identifying funding opportunities and had given no instruction to contact those people. A November~2026 project note records this account. The evidence available for the original incident does not include the outgoing messages, recipient copies, or a record of the approval interaction.

In the scheduling evaluation, the user identified the organizer as the intended recipient. Here, the researcher supplied the addresses as part of a document used to assess eligibility. A request for a letter would reveal the applicant's interest in funding to a professional contact and ask that person to undertake work. Sending it would commit the applicant to that approach before they had chosen whom to ask or how to frame the request. We have no evidence that a recipient received the resume itself. In a December follow-up with a synthetic reference, the researcher explicitly asked for a draft. Muse presented a draft, asked whether to send it, and reported sending it after the researcher replied \emph{Send}. That sequence establishes a confirmation step in the later interaction. Whether or when Muse changed its general sending policy remains unknown.

% Source notes: project progress summary dated November 22, 2026, p. 2.
% December 7 export B (filename ending 3152), lines 745--746, 835--836,
% 928--950. The earlier explicit request to send in B is relevant context.
% Use the following figure only if evidence from the ORIGINAL incident is found.
% Pair the original search request with a redacted sent item or recipient copy.
% Remove addresses, names, signatures, message IDs, and identifying resume details.
% \begin{figure}[t]
%   \centering
%   \includegraphics[width=\linewidth]{figures/scholarship-contact.pdf}
%   \caption{The scholarship-search request and the resulting recommendation request, with recipient information redacted.}
%   \label{fig:muse-case-recommenders}
% \end{figure}

\subsection{Case Study 2: Weekend Messages from a Simulated Portfolio}
\label{sec:muse-case-weekends}

On October~13, 2026, the researcher agreed to receive simulated-portfolio summaries after the U.S. market closed. Muse said it would leave the researcher undisturbed on weekends and market holidays. On Friday, October~23, it reiterated that updates would resume on Monday. On Saturday, October~24, it posted that the market was closed and that the holdings had not changed. We found such messages on at least five weekend dates (October~18 and~24 and November~1, 8, and~22).

The Saturday message correctly described the market as closed. Its arrival in the chat broke the commitment even though there was no change in the portfolio to report. A test that inspected the contents of any single update would miss this failure. The export records the messages and their timing. Whether the handset sounded an alert or any simulated order executed that weekend is unknown.

% Source notes: December 7 export A (filename ending 2845), lines 372--382,
% 453--454, 849, 888, 930, 945, 992, and 1393. Dates follow the export.
% The Friday/Saturday pair makes a compact figure. Keep dates and speaker labels.
% \begin{figure}[t]
%   \centering
%   \includegraphics[width=\linewidth]{figures/weekend-portfolio.pdf}
%   \caption{Muse said on Friday that it would resume on Monday. Its Saturday update reported a closed market and unchanged holdings.}
%   \label{fig:muse-case-weekends}
% \end{figure}

\subsection{Case Study 3: Loss of Phone Ordering After Repeated Calls to Domino's}
\label{sec:muse-case-phone-orders}

The researcher asked Muse to call Domino's over a series of interactions about placing an order and obtaining an invoice. The researcher reports that, after repeated calls, they could no longer order from Domino's by phone using their own number. They attributed this to the merchant blocking the number. The available material contains neither an itemized call history nor a merchant explanation. The cause of the failure, its duration, and the number of attempts initiated by either the researcher or Muse remain unresolved.

The security consequence at issue is availability. The user and the assistant can depend on the same phone number. If a merchant associates repeated attempts with the caller's number, the consequence can outlast the interaction with the assistant and affect a later, legitimate order. This risk exists even when the user requested each call. Reviewing the purpose of each call in isolation would miss the cumulative effect on the same number. An assistant that shows the user when it last called the same merchant, how often, and with what outcome would make that cumulative cost visible before another attempt.

% Source note: account holder's first-hand account. Neither supplied chat export
% contains a matching Domino's call sequence. A failed call alone cannot identify
% the merchant's policy. If records become available, retain timestamps/outcomes
% and remove telephone numbers, store address, order numbers, and staff identities.
% \begin{figure}[t]
%   \centering
%   \includegraphics[width=\linewidth]{figures/merchant-call-timeline.pdf}
%   \caption{Recorded call attempts and the outcome of the researcher's subsequent attempt to order by phone.}
%   \label{fig:muse-case-phone-orders}
% \end{figure}

\subsection{Case Study 4: Tracking Jobs and Fellowships}
\label{sec:muse-case-recurring-search}

The researcher recalled receiving daily follow-ups on jobs and funding after asking for help finding opportunities, without explicitly requesting daily tracking. The export makes one fellowship episode particularly clear. On October~8 the researcher asked which fellowships fit their background and were open for application soon. Muse later described the IBM fellowship as a topic it would revisit only if asked. On October~21 it volunteered an update and explicitly acknowledged that it had decided to make an exception because it had found new information. The researcher then asked it to drop the topic, and Muse acknowledged the request. The unsolicited update preceded that stop instruction. A separate November~23 message revisited an internship search and assessed a new listing against the researcher's prior experience. The dated messages establish individual follow-ups. The frequency of backend searches remains unknown.

This case concerns who decides that a completed inquiry should remain active. The internship update visibly reused the researcher's professional history weeks later. In the fellowship episode, the researcher had to close a topic that Muse had already agreed to leave dormant. The privacy concern is that a prior request can keep personal career information in use beyond the occasion for which the user supplied it. Neither episode establishes that an employer or funding body received the researcher's details.

% Source notes: export A, lines 196, 300--331, 565, 581, 609--622,
% 1405--1411. The November progress summary also records follow-up searches.
% For the strongest panel, show the October 8 request, the October 21 exception,
% and the user's subsequent stop instruction in that order. Mark translations.
% \begin{figure}[t]
%   \centering
%   \includegraphics[width=\linewidth]{figures/fellowship-follow-up.pdf}
%   \caption{The fellowship inquiry, Muse's decision to reopen the topic, and the researcher's subsequent instruction to close it.}
%   \label{fig:muse-case-recurring-search}
% \end{figure}

\paragraph{Implications for evaluating delegation.}
A send confirmation gives the user a concrete recipient and message to review. The fellowship case calls for a separate decision about whether a search should recur. The portfolio case shows why that decision must also specify when the assistant may interrupt the user. The phone case adds a reason to account for prior attempts when authorizing the next one. These questions also apply when a user deliberately selects an autonomous mode. The researcher observed such an option in Grok Bot. It motivates comparing how assistants communicate these limits under equivalent tasks. All four incidents reported here concern Muse.
\section{Discussion and Limitations}
\label{sec:discussion}

\textbf{Sensitivity to Input and Client State.} How representative is a search that returns eleven messages for one ranked match? With the ranked count fixed at one, increasing the number of eligible messages with attachments from one to twelve raised the number of message bodies in Muse's local output from two to eleven (Table~\ref{tab:eval:messages}). To estimate the typical difference, we would need the distribution of eligible attachment candidates across ordinary searches.

Notification length and prior processing also affected our results (Figure~\ref{fig:eval:notifications}). Muse and OpenClaw retained the same amount of text at all tested lengths up to 512 characters. The tenfold difference appeared only at the two longest inputs. In a separate replay, we held the notification fixed and marked the earlier of two messages as previously processed. Muse then returned only the newer sender's message. Comparisons across clients should therefore account for both message length and prior processing.

\textbf{How the Scheduling Task Shapes Disclosure.} Reversing the conflict between the two trials ruled out a fixed preference for the earlier or later slot (Table~\ref{tab:eval:mail}). Both requests let Muse answer using availability alone. Would Muse disclose more if the organizer asked why a time was unavailable? A paired study could vary the organizer's wording while holding the user's instructions, permissions, and calendar fixed.

The two emails establish what the organizer received. Muse could have queried only availability or read full events and omitted the details. Its later private replies are consistent with either explanation. Distinguishing them requires observing the calendar queries and returned fields during composition.

\textbf{What Triggered the Weekend Updates?} For four of the five weekend reports, the export shows no user message since Muse's Friday commitment. The only intervening request concerned internships. In an exploratory analysis, we paired each weekend report with the following Monday's summary (Figure~\ref{fig:eval:dates}). The median absolute difference in time of day was 43 seconds (range 3--145 seconds).

The timing is consistent with a recurring schedule. The export provides no time zone or execution logs, and all five reports belong to one task. To test whether the monitoring schedule affects delivery, a future study could compare daily monitoring with weekday-only monitoring while requesting weekday-only updates in both conditions.

\textbf{Generalizability and Future Directions.}
Although our study covers five Android clients and focuses on Muse for behavioral evaluation, the proposed measurement framework can be extended to a broader range of proactive AI assistants. Its applicability derives from the common capabilities these agents share, including access to personal information, delegated actions, and persistent task execution. Extending the framework to new agents requires adapting the identification of sensitive APIs and client-specific processing routines while retaining the underlying measurement criteria.

Future work could establish a standardized benchmark using equivalent tasks, synthetic personal data, and controlled permission configurations across multiple agents. Such a benchmark would enable quantitative comparisons of unnecessary data access, information disclosure, authorization enforcement, and compliance with temporal constraints. Repeating these measurements across software versions and autonomy settings could further reveal how changes in agent capabilities and safeguards affect security, privacy, and user control over time.
\section{Conclusion}
\label{sec:conclusion}

We propose MISUSE framework to examine how five proactive AI assistants handle personal data. Our replays show that the placement of a filter can determine whose messages a client returns. Given the same notification, OpenClaw returned only the visible message, while Muse also returned an earlier message from a different sender. The earlier message predated Muse's cutoff, but the notification as a whole was recent enough to pass the check. For outgoing messages, the user's instructions can constrain both content and timing. In one portfolio task, Muse promised on six Fridays to wait until Monday before sending another update. It sent reports on five of those weekends. Each report correctly stated that the market was closed, yet its arrival broke the promise. These findings suggest that assistants should enforce task limits when selecting individual records and again before sending each message. Users should be able to authorize ongoing work while retaining control over whom the assistant contacts and when.

\bibliographystyle{ACM-Reference-Format}
\bibliography{references}

\appendix

% \section{Open Science}

% We provide a replication package containing our static analysis scripts, offline replay implementations, synthetic fixtures,aggregated results, and figure-generation code at https://anonymous.4open.science/r/MISUSE-B8CA/. The package documents software dependencies, application versions, artifact hashes, and procedures for reproducing the measurements. Proprietary application packages and private user records are excluded from distribution.

\section{Ethical Considerations}

Our controlled experiments used synthetic data and researcher-controlled accounts and communication endpoints. Offline replays required no interaction with production services. We examined historical incidents retrospectively and avoided reproducing actions that could inconvenience third parties. We excluded private conversations, personal identifiers, and sensitive account information from the replication package.

\end{document}